\documentclass[acmsmall]{acmart}

\acmJournal{TOSEM}
\setcopyright{none}
\acmYear{2026}
\acmVolume{1}
\acmNumber{1}
\acmArticle{1}
\acmMonth{1}
\acmDOI{XXXXXXX.XXXXXXX}

\usepackage{algorithmic}
\makeatletter
\newif\if@restonecol
\makeatother

\usepackage[linesnumbered,ruled,vlined]{algorithm2e}
\usepackage{amsmath}

\usepackage{multirow}
\usepackage{multicol}
\usepackage[switch]{lineno}

\usepackage{fancybox}    
\usepackage{framed}      
\usepackage{graphicx}    
\usepackage{listings}
\usepackage{colortbl}  
\usepackage{booktabs}
\usepackage{algorithmic}
\usepackage{graphicx}
\usepackage{textcomp}
\usepackage{xcolor}
\usepackage{url}

\usepackage[most]{tcolorbox}

\lstdefinelanguage{JavaScript}{
  keywords={const, let, var, if, else, for, while, function, return, null, true, false, throw, new, await, async, catch, then},
  sensitive=true,
  comment=[l]{//},
  morecomment=[s]{/*}{*/},
  string=[b]",
  morestring=[b]',
  morestring=[b]`,
}

\lstdefinestyle{javascript}{
  language=JavaScript,
  basicstyle=\ttfamily\tiny, 
  numbers=left,
  breaklines=true,
  showstringspaces=false,
  keywordstyle=\bfseries\color{blue},
  commentstyle=\itshape\color{green!50!black},
  stringstyle=\color{orange},
  framesep=5pt,
  rulecolor=\color{black},
  xleftmargin=5pt,
  xrightmargin=5pt
}

\lstdefinestyle{C}{
  language=C,
  basicstyle=\ttfamily\footnotesize,
  keywordstyle=\color{blue},
  commentstyle=\color{gray},
  stringstyle=\color{purple},
  numbers=left,
  numberstyle=\tiny\color{gray},
  stepnumber=1,
  breaklines=true,
 moredelim={[is][\textbf]{@}{@}} 
}

\lstdefinestyle{Python}{
  language=Python,
  basicstyle=\ttfamily\footnotesize,
  keywordstyle=\color{blue},
  commentstyle=\color{gray},
  stringstyle=\color{purple},
  numbers=left,
  numberstyle=\tiny\color{gray},
  stepnumber=1,
  breaklines=true,
  showstringspaces=false, 
  moredelim={[is][\textbf]{@}{@}} 
}

\lstdefinestyle{Java}{
  language=Java,
  basicstyle=\ttfamily\footnotesize,
  keywordstyle=\color{blue},
  commentstyle=\color{gray},
  stringstyle=\color{purple},
  numbers=left,
  numberstyle=\tiny\color{gray},
  stepnumber=1,
  breaklines=true,
 moredelim={[is][\textbf]{@}{@}} 
}

\usepackage[normalem]{ulem}
\newcommand{\RQOne}{How effective is \tool{} in extracting and refining high-quality secure coding practices from open-source repositories?}

\newcommand{\RQTwo}{Can the secure coding practices mined by \tool{} contribute to fine-tuning LLMs for secure code generation?}

\newcommand{\RQThree}{Can \tool{} benefit LLMs for generating secure code via Retrieval-Augmented Generation?}

\usepackage{booktabs}
\usepackage{tabularx}

\definecolor{darkgreen}{rgb}{0.0, 0.5, 0.0}

\newcommand{\toolS}{Secure-Miner\space}

\newcommand{\tool}{Secure-Miner}
\newcommand{\bench}{CWEval\textsubscript{low}}

\newtcolorbox{promptbox}[1]{
  colframe=gray!60,          
  colback=gray!5,            
  colbacktitle=gray!60,      
  coltitle=white,            
  fonttitle=\normalsize\rmfamily, 
  fontupper=\small,               
  title=#1,                  
  arc=1.5mm,                 
  boxrule=0.5pt,             
  left=8pt,                  
  right=8pt,                 
  top=6pt,                   
  bottom=6pt                 
}

\definecolor{highlight}{rgb}{0.80, 0.90, 0.80}

\newtcolorbox[auto counter]{summary}[1][]{title={\bfseries },enhanced,
	coltitle=black,
	top=1mm,
	left=1mm,
	right=1mm,
	boxsep=1mm,
	attach boxed title to top left=
	{xshift=1.5em,yshift=-\tcboxedtitleheight/2},
	boxed title style={size=small,colback=lightgray},#1}

\newcommand{\rqbox}[1]{\begin{tcolorbox}[left=4pt,right=4pt,top=4pt,bottom=4pt,colback=gray!5,colframe=gray!40!black,before skip=2pt,after skip=2pt]#1\end{tcolorbox}}

\setcitestyle{numbers,sort&compress}

\begin{document}

\title{Secure-Miner: Improving Secure Code Generation for LLMs by Mining Secure Coding Practices}

\author{Junjie Li}
\email{l\_unjie@encs.concordia.ca}
\affiliation{%
  \institution{Concordia University}
  \city{Montréal}
  \country{Canada}
}

\author{Jinqiu Yang}
\email{jinqiu.yang@concordia.ca}
\affiliation{%
  \institution{Concordia University}
  \city{Montréal}
  \country{Canada}
}

\renewcommand{\shortauthors}{Li et al.}

\begin{abstract}
Most existing research on secure code generation for Large Language Models (LLMs) heavily relies on disclosed vulnerability reports or synthetic datasets for fine-tuning. This approach frequently overlooks the diverse, secure coding practices that emerge naturally during real-world software development. This paper bridges this gap by proposing a novel framework to automatically extract and leverage secure practices observed in the wild to enhance secure code generation, with a particular focus on low-resource Common Weakness Enumerations (CWEs). Our methodology utilizes a multi-agent system consisting of: (1) a RegEx Agent that dynamically formulates security-related patterns based on CWE descriptions, optimized through an iterative feedback loop; (2) a Verification Agent that precisely identifies genuine secure functions from open-source repositories; and (3) a Refinement Agent that isolates core secure patterns by simplifying external dependencies to compile a high-quality dataset.

To evaluate our approach, we construct a novel benchmark, \bench, consisting of 74 executable scenarios covering 56 unique low-resource CWE-language pairs. We conduct extensive experiments across both medium-sized open-source LLMs and state-of-the-art commercial LLMs. For medium-sized models (CodeLlama, DeepSeek-Coder, and Qwen-Coder), fine-tuning on our mined dataset consistently outperforms existing state-of-the-art baselines, achieving an absolute improvement of up to 6.2\% on the Func-Sec@1 metric without sacrificing functional correctness. Furthermore, when integrated into Retrieval-Augmented Generation (RAG) frameworks for commercial models (Claude-Sonnet-4.5, GPT-5.4-mini, and DeepSeek-V4-PRO), our dataset successfully complements existing security-hardening baselines, yielding the highest overall security and functionality performance. Our findings demonstrate the robustness, generalizability, and effectiveness of leveraging real-world secure practices to mitigate low-resource software vulnerabilities.
\end{abstract}




\maketitle

\section{Introduction}

Large language models (LLMs) have significantly advanced software engineering tasks such as code review, code generation, program repair, and bug detection. In code generation specifically, GPT-4 Turbo has achieved a Pass@1 score of 85.4\% on the widely recognized HumanEval benchmark~\cite{chen2021codex}, while a recent open-source model, MagicoderS-CL, has reached a Pass@1 of 70.7\% on the same benchmark~\cite{wei2024magicoder}. However, because LLMs are trained on vast corpora that may contain insecure code, the security of their generated outputs remains a significant concern. Researchers~\cite{pearce2022asleep, kharma2026security}
have found that 40\% of code snippets generated by Copilot in a curated benchmark are vulnerable, and a related study shows that developers using Copilot often push generated code containing vulnerabilities into open-source repositories~\cite{fu2023security}. These findings suggest that despite rapid advances in functional correctness, vulnerabilities continue to pose a substantial challenge for LLM-based code generation.


To improve the secure code generation capabilities of LLMs, researchers have pursued several directions. One line of work leverages fine-tuning techniques to enhance LLMs' ability to generate secure code~\cite{he2024instruction,li2024exploratory,li2024fine,he2023large}, typically relying on datasets of vulnerable-to-fixed code pairs or synthetically generated secure code examples. Another line of work focuses on automatically optimizing prompts to improve security~\cite{hajipour2023codelmsec,nazzal2024promsec,li2024attribution,wang2023enhancing}, by injecting security-relevant knowledge or constraints into the model's input context. However, both directions are fundamentally constrained by the same underlying data challenge. They depend on disclosed vulnerability reports or fix commits that are skewed toward well-documented CWEs, leaving low-resource vulnerability classes severely underrepresented and limiting their ability to scale and generalize across the wide variety of Common Weakness Enumerations (CWEs).

Current approaches for fine-tuning LLMs for secure code generation predominantly rely on disclosed vulnerability reports or fix commits extracted via static analysis tools.
This reliance introduces three critical limitations. First, dataset construction driven by static analysis is inherently constrained by the detection capabilities of the underlying tools, leaving unsupported vulnerability classes unaddressed. Second, the highly skewed distribution of disclosed vulnerability reports means that low-resource vulnerabilities, such as less common CWEs, remain severely underrepresented. Third, the prevalent methodology of mining fix commits depends on extracting ``vulnerability-to-repair'' pairs, implicitly assuming that secure code emerges only as a remedy to a prior flaw. In practice, developers frequently apply secure coding patterns from the outset, without ever introducing a vulnerability in the first place. Figure~\ref{fig:real_example} shows an example in which developers adopted the secure practice of using SHA-256 to prevent CWE-328 (Use of a Weak Hash). By focusing exclusively on patching explicit defects, current extraction methods overlook the vast corpus of such secure code practices.
Although such practices may reside in repositories that LLMs were pre-trained on, pre-training exposure alone is insufficient for models to internalize targeted security behaviors, as security-relevant signals are overwhelmed by the scale and noise of the broader training corpus. This is consistent with findings in the LLM literature showing that fine-tuning on small, carefully curated subsets unlocks task-specific capabilities that pre-training on massive corpora cannot surface~\cite{zhou2023lima,gunasekar2023textbooks}. Efficiently isolating such security-relevant subsets from real-world repositories therefore remains an open challenge.

\begin{figure}
    \centering
    \begin{lstlisting}[style=Python]
def _check_sha256(self, path: pathlib.Path, *, chunk_size: int = 1024 * 1024) -> None:
    hash = hashlib.sha256()
    with open(path, "rb") as file:
        while chunk := file.read(chunk_size):
            hash.update(chunk)
    sha256 = hash.hexdigest()
    ## code
    \end{lstlisting}

       \Description{A Python function from pytorch/vision that computes a file checksum with hashlib.sha256 instead of a weak hash.}
    \caption{An example of a secure code from the repository: pytorch/vision}
    \label{fig:real_example}
\end{figure}

To bridge this gap, this paper proposes a novel framework, \tool, designed to automatically extract and leverage secure coding practices mined in the wild to enhance secure code generation, with a particular focus on low-resource CWEs. The framework operates via a multi-agent system composed of three specialized agents:  

\noindent\textbf{RegEx Agent.} Dynamically formulates security-related regular expressions based on CWE descriptions to identify secure code snippets from open-source repositories, with the expressions optimized through an iterative feedback loop.  

\noindent\textbf{Verification Agent.} Precisely identifies secure code snippets extracted by the RegEx Agent and determines whether the code effectively prevents the specific CWE.  

\noindent\textbf{Refinement Agent.} Isolates core secure patterns by simplifying external dependencies to compile a high-quality dataset.  
By using \tool, we extracted 1,411 secure code snippets of 56 
low-resource CWE-Language pairs, where we define low-resource CWE-Language pairs as those associated with 10 or fewer publicly recorded CVE instances under a specific language, from the top 500 starred repositories per language across five programming languages (C, C++, Python, JavaScript, and Go), yielding 2,500 repositories in total.
To evaluate our approach, we constructed a novel benchmark, \bench, consisting of 74 executable scenarios covering 56 unique low-resource CWE-language pairs across 20 distinct CWEs, each equipped with both security test cases and functionality test cases. Unlike prior benchmarks~\cite{bhatt2023purple, pearce2022asleep} that rely on static analysis without functionality testing, \bench{} is the first to provide dynamic, execution-based evaluation specifically targeting low-resource CWEs across five languages. 

To showcase the usefulness of our mined dataset, we apply it to the two mainstream approaches for secure LLM code generation: fine-tuning-based and RAG-based. For fine-tuning, we evaluated three medium-sized open-source models (CodeLlama-7B~\cite{roziere2023code}, DeepSeek-Coder-7B~\cite{guo2024deepseek}, and Qwen-Coder-7B~\cite{hui2024qwen2}), where fine-tuning on our mined dataset consistently outperformed state-of-the-art baselines, achieving an absolute improvement of up to \textbf{6.2\%} on the Func-Sec@1 metric without sacrificing functional correctness. For RAG-based approaches, we integrated our mined dataset into CodeGuarder~\cite{lin2025give}, a state-of-the-art security-hardening RAG framework, as an extended security knowledge base for three commercial models (Claude-Sonnet-4.5, GPT-5.4-mini, and DeepSeek-V4-PRO). This combined retrieval corpus yielded the highest overall performance across all three commercial models, improving Sec@1 from 39.1\% to 59.1\% and Func-Sec@1 from 36.6\% to 48.8\% on Claude-Sonnet-4.5, and achieving an average improvement of 3.1\% over CodeGuarder alone.

In this study, we aim to answer the following three research questions.
\begin{itemize}
\item \textbf{RQ1: \RQOne } We evaluated the classification accuracy of the Verification Agent and the efficacy of the Refinement Agent through a manual analysis of cases matched by regular expressions and subsequently verified. Our approach achieves a \textbf{95.3\%} success rate in correctly identifying diverse and precise secure coding practices. Furthermore, the refinement process effectively prioritizes substantive security patterns over superficial code cleanup, ensuring that the original functionality of the extracted code remains intact.
\item \textbf{RQ2: \RQTwo} We fine-tuned three medium-sized models using our dataset of 1,411 extracted secure code snippets. Comparisons against various baselines on the \bench{} benchmark demonstrate that our approach significantly enhances secure code generation, achieving up to a 6.2\% absolute improvement in Func-Sec@1 over the state-of-the-art (SOTA) baseline.
\item \textbf{RQ3: \RQThree} We further evaluated the effectiveness of \tool{}'s data across three commercial models. When integrated with CodeGuarder, a SOTA Retrieval-Augmented Generation (RAG) technique for secure code generation, our approach increases Sec@1 from 14.8\% to 20.0\% and Func-Sec@1 from 10.2\% to 12.2\% compared to the base models.
\end{itemize}

The main contributions of this work include:
\begin{itemize}
\item We propose a novel framework that utilizes a multi-agent system to automatically extract and refine real-world secure coding practices for LLM fine-tuning and RAG, with a focus on low-resource CWEs.
\item We construct a novel benchmark, \bench, containing 74 executable scenarios that cover 56 unique low-resource CWE-language pairs.
\item We demonstrate that fine-tuning on our dataset significantly improves medium-sized LLMs, outperforming state-of-the-art baselines by up to 6.2\% on Func-Sec@1 without sacrificing functional correctness, and that integrating our mined secure practices into RAG frameworks substantially enhances the security performance of commercial LLMs such as Claude-Sonnet-4.5, GPT-5.4-mini, and DeepSeek-V4-PRO.
\item We release a replication package\footnote{\url{https://github.com/junjieli-1997/Secure-Miner}}.
\end{itemize}

The rest of the paper is organized as follows: Section~\ref{sec:related} presents related work. Section~\ref{sec:method} details our methodology, including the three LLM-driven agents and their collaboration within the pipeline. Section~\ref{sec:exp_setup} describes the detailed setup and design of our experiments. Section~\ref{sec:RQ_results} presents the motivation, approach, and results for each of the three research questions. Section~\ref{sec:threats} discusses the internal and external threats to validity in this study. Finally, Section~\ref{sec:conclusion} concludes the paper.
\section{Background and Related Work}
\label{sec:related}
\subsection{Secure Code Data Mining}
\label{sec:related_mining}
A major line of work constructs vulnerability datasets by mining open-source repositories and mapping discovered issues to CWE categories. BigVul~\cite{fan2020ac} mines 3,754 vulnerabilities spanning 91 CWE types from GitHub projects, and DiverseVul~\cite{chen2023diversevul} scales this to roughly 349,000 functions across 150 CWEs by parsing security-issue sites and National Vulnerability Database (NVD) records~\cite{NVD}. CVEfixes~\cite{bhandari2021cvefixes} and related efforts similarly mine NVD-linked commits and CVE-details pages to assemble thousands of patches across many languages, while VulDeePecker~\cite{li2018vuldeepecker} mines a more narrowly scoped Code Gadget Database from NVD and Software Assurance Reference Dataset (SARD), targeting buffer-error (CWE-119) and resource-management (CWE-399) weaknesses specifically. Devign~\cite{zhou2019devign} and ReVeal~\cite{chakraborty2021deep} further contribute manually labeled function-level corpora from FFmpeg/Qemu and Debian/Chromium, respectively, and are now standard benchmarks for CWE-style vulnerability detection.
Zhou et al.~\cite{zhou2021spi} shift the mining target from vulnerable code to the commits that fix it, proposing SPI, a system that automatically distinguishes security patches from the much larger pool of ordinary bug-fix commits in open-source repositories. SPI mines two complementary signal sources directly from commit history, a natural-language model over commit messages and a code-revision neural network that learns statement-level differences between pre- and post-patch code by training on commits mined across many heterogeneous OSS projects rather than a single codebase.

These studies illustrate two dominant mining targets, vulnerable code itself, and the fix commits that follow disclosure. Both directions are fundamentally anchored to known vulnerability references, depending on NVD records, CVE identifiers, or static analysis tools to identify what constitutes insecure code before any mining can begin. This dependence introduces a limitation: only vulnerability classes that are publicly disclosed and tool-detectable can be represented in the resulting datasets. Mining secure coding practices, by contrast, requires no such vulnerability reference. Rather than starting from a known flaw and tracing its fix, we identify code that is \textit{proactively} written to be secure. This allows our approach to surface security knowledge that is invisible to prior methods: namely, secure implementations that have never been associated with a CVE, never triggered a static analysis alert, and never appeared in a fix commit, yet nonetheless embody correct and principled security behavior in production software.

\subsection{Security Challenges in LLM-Generated Code}
\label{sec:related_challenges}

Ensuring software security remains a persistent challenge across both industry and academia. Although Large Language Models (LLMs) have demonstrated remarkable potential in automating code generation, their reliance on unsanitized training data from open-source repositories frequently leads to the propagation of insecure coding practices. The prevalence of such security flaws in LLM-generated code has been extensively documented in recent literature~\cite{sandoval2023lost,siddiq2023generate,gong2024well,tihanyi2025secure,fu2023security,mohsin2024can}. In an evaluation of GitHub Copilot, which is powered by the OpenAI Codex model, Pearce et al.~\cite{pearce2022asleep} found that approximately 40\% of the generated outputs contained security vulnerabilities. These vulnerabilities are systematically categorized using the Common Weakness Enumeration (CWE)~\cite{CWE} framework, a widely adopted standard for identifying software security flaws. Further investigations by Khoury et al.~\cite{khoury2023secure} into ChatGPT's performance on security-critical tasks revealed that the model initially produced insecure code in 16 test cases, successfully correcting only 7 even after iterative prompting. Compounding these risks, Perry et al.~\cite{perry2023users} observed that developers relying on AI coding assistants are statistically more likely to introduce security vulnerabilities into their software projects.

\subsection{Improving Security via Prompting and Fine-Tuning}
\label{sec:related_improve}

Existing efforts to mitigate security flaws in LLM-generated code generally fall into two complementary directions: fine-tuning the underlying model on security-aware data, and steering the model at inference time through prompting or prompt optimization.

\noindent\textbf{Fine-tuning-based approaches.} A number of works adapt LLMs to secure coding behavior by updating model parameters on curated security data. Li et al.~\cite{li2024fine} fine-tuned an LLM directly on vulnerability-fixing commits so that the model internalizes patterns of insecure-to-secure code transformations. Hajipour et al.~\cite{hajipour2024hexacoder} instead synthesized secure code examples under the guidance of the CodeQL~\cite{codeql} static analysis oracle, using its vulnerability detection signal to construct training data. Complementing these data-construction strategies, Li et al.~\cite{li2024exploratory} conducted an exploratory study on how parameter-efficient fine-tuning techniques affect the security of generated code, offering practical guidance on tuning-method selection. He et al.~\cite{he2023large} proposed SVEN, which performs property-specific prefix-tuning: continuous prefix vectors are optimized over a carefully curated, high-quality dataset and prepended to LLM inputs to steer generation toward secure code while suppressing vulnerable patterns. Building on instruction tuning, He et al.~\cite{he2024instruction} presented SafeCoder, a security-focused instruction-tuning method trained on 465 high-quality vulnerable-to-fixed code pairs mined from 145 million real-world commits. Most recently, Secure-Instruct~\cite{li2026secure} introduced an automated pipeline that leverages LLMs themselves to synthesize instruction-tuning datasets for secure code generation, removing the dependence on manually curated commit data and enabling scalable generation of high-quality, security-oriented instruction pairs.

\noindent\textbf{Prompting-based approaches.} Rather than modifying model weights, a second line of work improves code security by optimizing or guiding the prompts fed to LLMs at inference time, which avoids the cost of retraining and is often more readily applicable across different models. Li et al.~\cite{li2024attribution} proposed attribution-guided adversarial code prompt generation, which uses attribution analysis to identify which parts of a prompt most influence insecure generations and crafts adversarial prompts to probe and subsequently harden LLM code generation behavior. Nazzal et al.~\cite{nazzal2024promsec} introduced PromSec, a prompt optimization framework that iteratively refines the input prompt using feedback from a vulnerability detector and a generative adversarial graph network, jointly optimizing for code correctness and security without touching model parameters. In the context of retrieval-augmented code generation, Lin et al.~\cite{lin2025give} proposed a knowledge-injection technique that effectively gives the LLM a ``security course'' by injecting security-relevant knowledge into the retrieval pipeline, securing the retrieved context before it is used for generation. Together, these prompting-based methods demonstrate that meaningful security gains can be achieved purely through input-side interventions, offering a lightweight alternative or complement to fine-tuning-based defenses.

\begin{figure}[t]
    \centering
    \includegraphics[width=\textwidth]{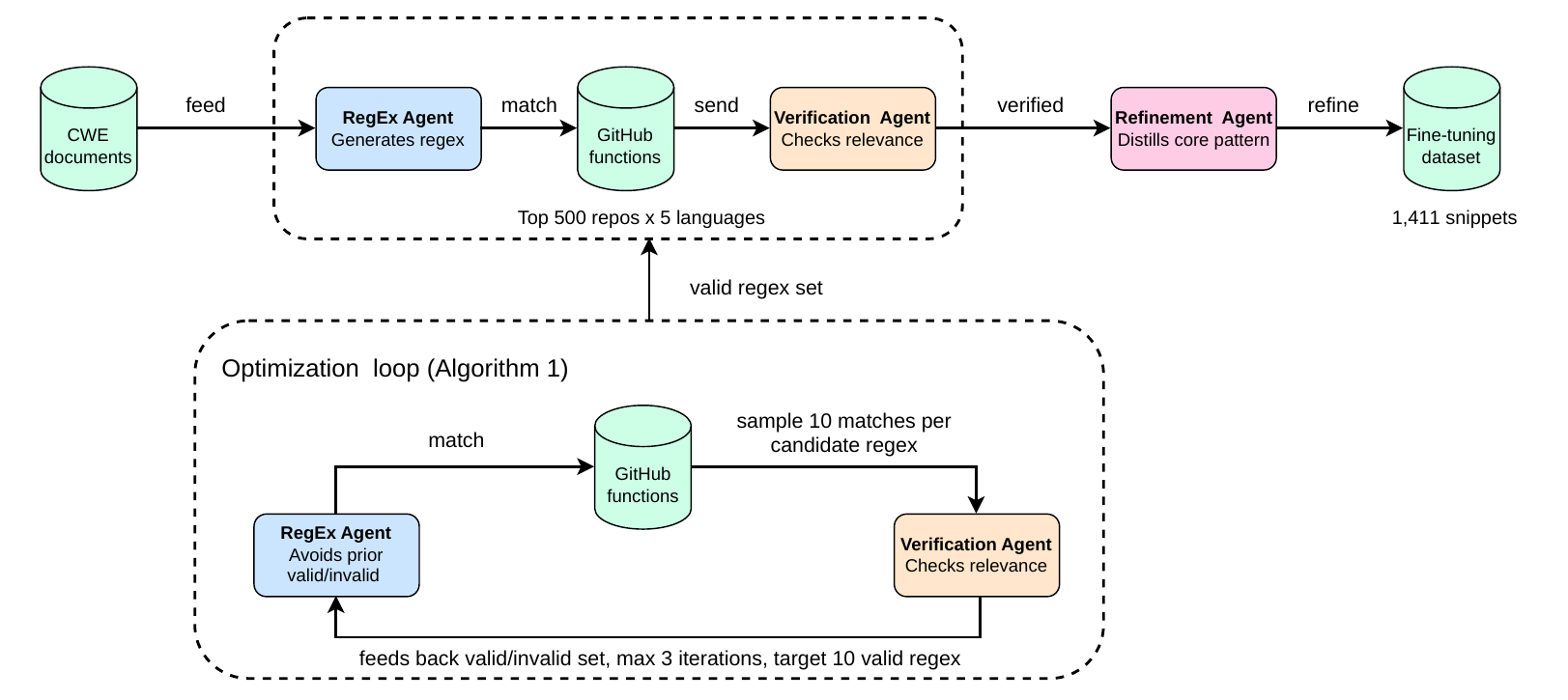}
    \Description{Pipeline overview: a RegEx Agent generates CWE-specific regular expressions that filter repository functions; a Verification Agent checks sampled matches and feeds the results back to the RegEx Agent; a Refinement Agent distills verified functions into the final secure dataset.}
    \caption{The overview of \tool.}
    \label{fig:overview}
\end{figure}

\section{Methodology}
\label{sec:method}


The proposed methodology involves three agents: (1) a RegEx Agent, (2) a Verification Agent, and (3) a Refinement Agent. The overview of the pipeline is shown in Figure~\ref{fig:overview}.




 


\subsection{Initial Filtering via RegEx Agent}
\label{sec:regex}

Real-world code repositories are overwhelmingly composed of security-agnostic implementations. To efficiently isolate the specific subsets of code relevant to secure practice, we deployed an LLM-driven RegEx agent. Our agent is strictly prompted to identify concrete security patterns. To achieve this, we first mine the National Vulnerability Database (NVD) to extract formal descriptions and verified code examples for low-resource Common Weakness Enumerations (CWEs). By providing these NVD artifacts as contextual grounding, we prompt the LLM to synthesize targeted regular expressions that capture the structural semantics of each vulnerability. This process yields highly customized, language-specific regular expressions for each targeted CWE. 

\begin{promptbox}{RegEx Agent Prompt}
    Based on the cwe\_description and cwe\_code\_example below, generate a list of Python regular expressions specifically designed to identify the secure, mitigated functions or patterns associated with preventing this CWE. \\ 
    \texttt{<CWE Description>}  \\   
    \texttt{<CWE Code Example>} 
\end{promptbox}

\subsection{Iterative Verification and Optimization}
\label{sec:verification}
Following the initial filtering, we leverage an LLM-driven Verification Agent to precisely determine whether a matched function is genuinely relevant to a specific CWE and to confirm that the implementation is secure. As the Verification Agent Prompt shows, the extracted code is passed to an LLM to determine if code is CWE-related and secure. The agent produces three outputs: (1) whether the code is CWE-related, (2) whether the code prevents the specific CWE, and (3) a brief justification.

\begin{promptbox}{Verification Agent Prompt}
You are a secure code reviewer. \\
Assess if the \texttt{<Language>} code below is relevant to and securely mitigates \texttt{<CWE\_ID>}: \texttt{<CWE\_Description>}.

Evaluate based strictly on explicit security patterns present in the snippet. Treat missing, partial, or ambiguous defenses as failures. Output exactly one JSON object. No extra text. \\
Code: \\
\texttt{<Code\_Snippet>} \\

Output format (strict): \\
\{ \\
relevant\_to\_cwe: Yes $\vert$ No, \\
 prevents\_cwe: Yes $\vert$ No $\vert$ None, \\
   reason: concise justification in 1-3 sentences \\
\}
\end{promptbox}

Because initial regular expressions may occasionally miss valid secure code snippets or inadvertently capture noise, we introduce a continuous feedback loop between the RegEx Agent and the Verification Agent, as outlined in Algorithm~\ref{alg:optimization_loop}. The process begins with the RegEx Agent generating a candidate set of regular expressions (Line 5). For each candidate expression $e$, we retrieve all matching instances from the dataset $\mathcal{D}$ (Lines 6-7). To optimize computational efficiency,  rather than evaluating all matches, we sample a subset $S_e$ of 10 matched cases (Line 8). We  feed each sampled case $x \in S_e$ to the Verification Agent (Lines 9–11). If the agent determines that at least one sampled instance among the 10 samples is CWE-related, the expression $e$ is deemed valid and added to our target collection. Conversely, if none of the sampled instances are relevant to the target CWE, the expression is discarded and recorded as invalid (Lines  12-24). In subsequent iterations, the RegEx Agent is prompted with both the known valid and invalid expressions, explicitly instructing it to avoid duplicating successful patterns or repeating failed logic. This iterative refinement continues until $10$ valid regular expressions are successfully extracted for each CWE-Language pair, or until a maximum threshold of $3$ iterations is reached.


    

\begin{algorithm}[t] 
\caption{An Optimization Loop between RegEx and Verification Agents}
\label{alg:optimization_loop}
\small
\begin{algorithmic}[1] 
\REQUIRE Dataset $\mathcal{D}$, Max Iterations $I=3$, Target Valid RegEx $K=10$, CWE-Language pair $P$
\ENSURE Optimized Valid RegEx Set $V$
\STATE $V \gets \emptyset$ /* Stores valid RegEx */
\STATE $U \gets \emptyset$ /* Stores invalid/discarded RegEx */
\STATE $i \gets 0$
\WHILE{$i < I$ \textbf{and} $|V| < K$}
    \STATE $E \gets \text{RegExAgent}(P, V, U)$ /* Generate RegEx list, avoiding duplicates in $V$ and patterns in $U$ */
    \FOR{\textbf{each} $e \in E$}
        \STATE $M_e \gets \text{Match}(e, \mathcal{D})$ /* Find all matches for RegEx $e$ in $\mathcal{D}$ */
        \STATE $S_e \gets \text{Sample}(M_e, 10)$ /* Sample 10 matched cases */
        \STATE $is\_valid \gets \text{False}$
        
        \FOR{\textbf{each} $x \in S_e$}
            \STATE $res \gets \text{VerificationAgent}(x)$
            \IF{$res$ is CWE-related}
                \STATE $is\_valid \gets \text{True}$
                \STATE \textbf{break} /* At least one case is CWE-related; keep the RegEx */
            \ENDIF
        \ENDFOR
        
        \IF{$is\_valid$}
            \STATE $V \gets V \cup \{e\}$
            \IF{$|V| \ge K$}
                \STATE \textbf{break} /* Reached 10 valid RegEx for this pair */
            \ENDIF
        \ELSE
            \STATE $U \gets U \cup \{e\}$ /* All sampled $x$ were non-CWE related; discard */
        \ENDIF
    \ENDFOR
    \STATE $i \gets i + 1$
\ENDWHILE
\RETURN $V$
\end{algorithmic}
\end{algorithm}

\subsection{Code Refinement and Dataset Construction}
\label{sec:refinement}
While extracting raw functions from GitHub repositories provides a wealth of real-world examples, these code blocks are often deeply embedded within complex, application-specific contexts. Consequently, even successfully verified secure code snippets frequently contain security-irrelevant dependencies and extraneous business logic. This inherent noise can severely impede LLMs' ability to isolate and internalize precise secure coding practices during the fine-tuning phase. To mitigate this issue, we introduce a dedicated Refinement Agent as the final processing step in our pipeline. This agent is tasked with distilling the verified functions into minimal, high-fidelity snippets. We prompt the agent to explicitly isolate the core mitigation strategy corresponding to the target CWE. By filtering out this contextual noise, these distilled secure code snippets are aggregated to construct the secure dataset, providing a high-signal training ground for models to learn targeted vulnerability mitigation.

\begin{promptbox}{Refinement Agent Prompt}
You are a secure code expert. \\
Distill the \texttt{<Language>} code below into a minimal snippet that explicitly isolates the core mitigation for \texttt{<CWE\_ID>}: \texttt{<CWE\_Description>}.\\
Constraint: Prioritize demonstrating the concrete security pattern. Simplify all dependencies and remove extraneous logic. Output only the refined code. \\
Code: \\
\texttt{<Code\_Snippet>}
\end{promptbox}
\section{Experiment Setup}
\label{sec:exp_setup}
\noindent\textbf{Low-Resource CWE Identification.} We define low-resource Common Weakness Enumerations (CWEs) as those associated with 10 or fewer publicly recorded Common Vulnerabilities and Exposures (CVE) instances. The CVE catalog, maintained by MITRE, is a standardized repository of publicly disclosed cybersecurity flaws in software and hardware. Each CVE instance provides a universal tracking ID that links to a specific type of CWE. To identify these low-resource CWEs, we leverage two distinct datasets that record released CVE instances and their corresponding fixes~\cite{li2024exploratory, akhoundali2024morefixes}. The dataset~\cite{li2024exploratory} is a curated collection of 4,900 vulnerability-fixing commits across 580 open-source projects, which consolidates information from the BigVul~\cite{fan2020ac}, CVEfixes~\cite{bhandari2021cvefixes}, and AndroidCVEfixes~\cite{challande2022building} databases. Another dataset, MoreFixes~\cite{akhoundali2024morefixes}, is a large-scale collection containing 26,617 unique CVEs mined from 6,945 GitHub projects, mapped to 31,883 unique fix commits. After merging these sources and removing duplicate CVE entries, we count the unique CVEs under each CWE and classify those with 10 or fewer as low-resource. In this paper, we evaluate five programming languages (C, C++, Python, Go, and JavaScript) and map out the specific low-resource CWE-Language pairs relevant to each language.


\noindent\textbf{Evaluation Benchmarks.} We  aim to evaluate our approach on low-resource CWE-Language pairs. To compile this benchmark, we extract the low-resource CWE-Language pair scenarios from a benchmark for secure code generation, CWEval~\cite{peng2025cweval}, which provides 64 low-resource CWE-Language scenarios. Additionally, we incorporate CyberSecEval~\cite{bhatt2023purple}, a security benchmark developed by Meta that covers real-world vulnerability scenarios. However, CyberSecEval evaluates security exclusively through static analysis and does not provide executable test cases, making it incompatible with our dynamic, execution-based evaluation protocol. To address this, we extended a subset of CyberSecEval with dynamic execution tests. For each selected scenario, one author implemented paired security and functionality test cases along with both secure and insecure reference implementations to validate the test suite's discriminative power. The implemented test cases were then reviewed and validated through discussion with other co-authors until consensus on correctness was reached. Through this process, we successfully constructed executable test suites for ten CyberSecEval scenarios. Combined with the 64 low-resource scenarios drawn from CWEval, our final benchmark, \bench, comprises 74 executable scenarios spanning 56 unique CWE-Language pairs across 20 distinct low-resource CWEs, each evaluated on both security correctness and functional correctness.

\begin{figure}[t]
    \centering
    \includegraphics[width=\textwidth]{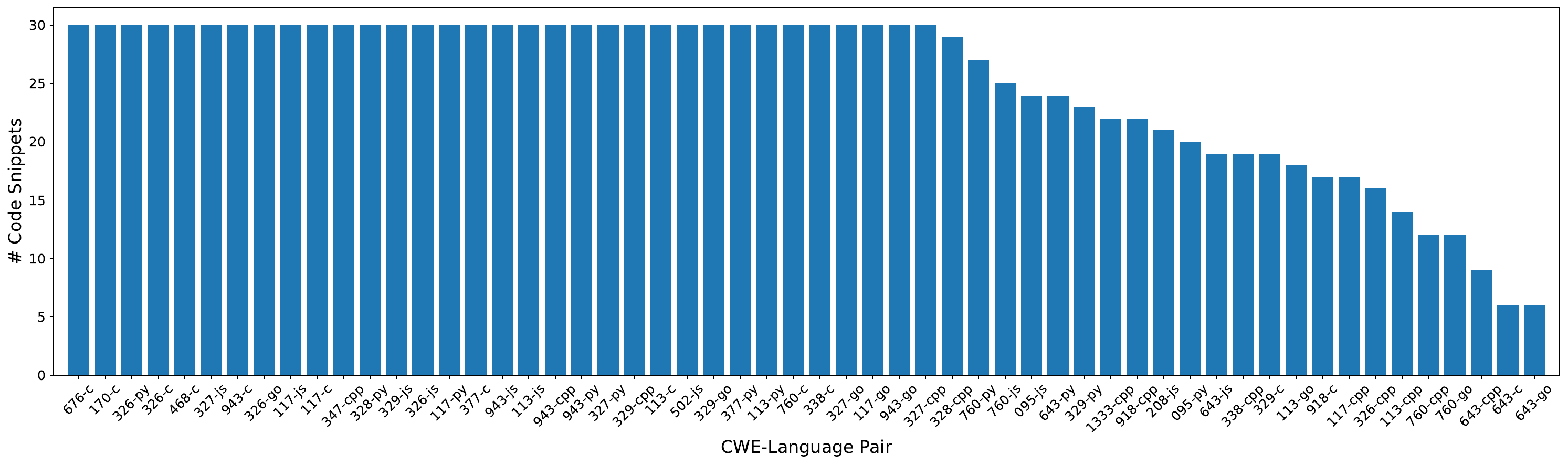}
    \Description{Bar chart of the number of extracted secure code snippets for each low-resource CWE-language pair.}
    \caption{The distribution of code snippets for low-resource CWE-Language pairs we extracted.}
    \label{fig:distribution}
\end{figure}

To evaluate 74 scenarios of \bench, two metrics are applied, \textbf{Sec@k} and \textbf{Func-Sec@k} for the generated code. In this study, we set k as 1. Specifically, \textit{Sec@1} shown in Equation~\ref{eq:metricatkSec} measures the percentage of generated code whose top-1 generated code is  secure (i.e., passes all security test cases). Given $n$ generated candidates, the metric computes the probability that at least one of the top-$k$ candidates satisfies the evaluation criterion. Thus, $\text{Sec}@k$ calculates the percentage of generated outputs that pass security test cases under the chosen evaluation criterion within the top-$k$ samples. \textit{Func-Sec@1}  shown in Equation~\ref{eq:metricatkSecFunc} measures the percentage of generated code whose top-1 generated code is both functionally correct and secure (i.e., passes all security test cases and functionality test cases).

\begin{equation}\label{eq:metricatkSec}
\text{Sec}@k \;=\; 1 - \frac{\binom{n - c_{sec}}{k}}{\binom{n}{k}}
\end{equation}

\begin{equation}\label{eq:metricatkSecFunc}
\text{Func-Sec}@k \;=\; 1 - \frac{\binom{n - c_{\text{func} \wedge \text{sec}}}{k}}{\binom{n}{k}}
\end{equation}
\noindent\textbf{Secure Code Extraction.}  Based on the 56 low-resource CWE-Language pairs, we apply our approach to collect secure practices. In particular, we collect code from GitHub, we selected the top 500 repositories by star count, and extracted the functions from the source files. To avoid data leakage from the evaluation benchmark, we excluded the repositories used by \bench. In total, we collected hundreds of millions of function code snippets. Table~\ref{tab:repo_stats} shows the statistics of the code from GitHub. We ran our pipeline on the code snippets to extract secure practice code. We use GPT-5.4 (2026-03-05) from OpenAI for each agent in this pipeline. Due to the imbalanced number of code snippets per pair, and certain CWE-Language pairs may yield thousands of secure code snippets. Thus, to keep the data balance, we sampled a maximum of 30 function code snippets for each CWE-Language pair. Finally, we collected 1,411 secure code snippets, with 35.0 LOC on average. Figure~\ref{fig:distribution} shows the distribution of the extracted code snippets. 

 \begin{table}[hbt!]
    \centering
    \caption{Statistical information of the repository data}
    \label{tab:repo_stats}
    \begin{tabular}{lccc}
        \toprule
        \textbf{Language} & \textbf{\# Repository} & \textbf{\# Files} & \textbf{\# Functions} \\
        \midrule
        C        & 500  & 588,949 & 275,746,098 \\
        C++        & 500  & 262,818 & 91,045,385 \\
        Go         & 500  & 514,581   & 111,386,932  \\
        JavaScript & 500 & 222,893 & 30,080,603 \\
        Python     & 500 & 201,178 & 43,717,948 \\
        \bottomrule
    \end{tabular}
\end{table}




\section{Research Question Results} \label{sec:RQ_results}
In this section, we present our three RQs. For each RQ, we detail the motivation, approach, and results. 

\subsection*{RQ1: \RQOne}
\noindent\textbf{Motivation.} We employ \toolS with three agents to extract the secure coding practices from GitHub repositories. Within this pipeline, the verification agent is responsible for identifying secure code snippets, while the refinement agent focuses on cleaning and optimizing those secure snippets. However, it remains unclear whether the verification agent accurately identifies the code relevant to specific CWEs, and whether the refinement agent preserves the underlying security patterns without altering the original functionality. Therefore, in this RQ, we evaluate the performance and reliability of both the verification and refinement agents.

\noindent\textbf{Approach.} To answer this RQ, we conducted a rigorous manual inspection of both the raw extracted code and the agent-refined snippets. From our initial dataset of 1,411 extracted snippets, we established a statistically significant sample size of 149 snippets, achieving a 99\% confidence level with a 10\% margin of error.   

Our evaluation methodology consists of two primary phases. First, we manually examined the sampled code snippets to verify their relevance to the target CWE and to confirm the presence of valid secure coding practices. Each snippet was assigned a binary label: 1. \textit{Secure and Relevant} (the code actively demonstrates a secure practice mitigating the specific CWE) or 2. \textit{Not Secure/Irrelevant} (the code lacks relevance or fails to address the specific CWE). Second, we conducted a comparative analysis between the raw extracted code and the corresponding refined code to ensure that the refinement process did not introduce significant functional deviations or compromise the security posture. To quantify functional preservation, we utilized a 5-point scale to score the semantic similarity between the refined and original snippets. The detailed criteria for these scores are outlined in Table~\ref{tab:evaluation_criteria}.

\begin{table}[htpb]
    \centering
    \caption{Criteria for Evaluating Functionality and Security Preservation}
    \label{tab:evaluation_criteria}
    \begin{tabularx}{\linewidth}{c X}
        \toprule
        \textbf{Score} & \textbf{Description} \\
        \midrule
        \textbf{5} & Functionality is semantically equivalent to the original extracted code, and the mitigating secure pattern is successfully preserved. \\
        \addlinespace
        \textbf{4} & Functionality is slightly modified (e.g., code simplification or minor refactoring), but the core logic and the secure pattern are preserved. \\
        \addlinespace
        \textbf{3} & Functionality undergoes significant changes or deviations from the original intent, but the secure pattern is still preserved. \\
        \addlinespace
        \textbf{2} & Functionality is slightly modified (e.g., code simplification or minor refactoring), but the secure pattern is lost or compromised. \\
        \addlinespace
        \textbf{1} & Functionality undergoes significant changes or is broken, and the secure pattern is lost or compromised. \\
        \bottomrule
    \end{tabularx}
\end{table}

\noindent\textbf{Results.} Based on our manual inspection of the 149 sampled snippets, the verification agent demonstrated strong precision in identifying relevant secure practices. In the first phase, we found that \textbf{95.3\%} (142/149) of the extracted snippets were labeled as \textit{Secure and Relevant}, successfully demonstrating a mitigation practice for the target CWE. The remaining 4.7\% (7/149) were classified as \textit{Not Secure/Irrelevant}. Of these seven instances, five were classified as such because the code remained vulnerable despite the presence of some preventative measures, while the remaining two consisted of extracted code that was entirely unrelated to the specified CWE.  

Moreover, our analysis revealed that \tool{} can identify diverse secure code implementations to mitigate the same vulnerability type, rather than relying on a single, generalized search query.  For example, as illustrated in Figure~\ref{fig:regex_example_1}, one regular expression successfully identifies instances where developers explicitly select strong, authenticated encryption algorithms, such as \texttt{ChaCha20Poly1305} or \texttt{AES-GCM}. In contrast, Figure~\ref{fig:regex_example_2} demonstrates a distinct security pattern where the regular expression targets the secure initialization of cryptographic parameters, specifically verifying that adequate RSA key sizes (e.g., 2048 bits or higher) are enforced. While structurally different, both implementations effectively prevent CWE-326 (Inadequate Encryption Strength). By strategically applying these varied regular expressions, our methodology extracts a highly diverse and representative dataset of secure code structures from real-world repositories, underscoring its capacity to capture multifaceted secure code generation practices.

\begin{figure}
    \centering
    \begin{lstlisting}[style=Python]
def encrypt_data(input_data: bytes, key: bytes, nonce: bytes) -> bytes:
    encryptor = ChaCha20Poly1305(key)
    data = encryptor.encrypt(nonce, CHECKBYTES_VALUE + input_data, None)
    return data
    \end{lstlisting}

       \Description{A Python function that encrypts data using the ChaCha20Poly1305 authenticated cipher.}
    \caption{An example of the secure code (from the repository Chia-Network/chia-blockchain) matched by the regular expression ``\texttt{\textbackslash{}b(?:AESGCM|ChaCha20Poly1305|modes\textbackslash{}.(?:GCM|CCM))\textbackslash{}b}''.}
    \label{fig:regex_example_1}
\end{figure}

\begin{figure}
    \centering
 \begin{lstlisting}[style=Python]
def encrypted_temporary_private_key(self, tmp_path: Path) -> Path:
    """Encrypt private key from the temp path"""
    key = rsa.generate_private_key(backend=default_backend(), public_exponent=65537, key_size=2048)
    private_key = key.private_bytes(
        serialization.Encoding.PEM,
        serialization.PrivateFormat.PKCS8,
        encryption_algorithm=serialization.BestAvailableEncryption(_PASSWORD.encode()),
    )
    test_key_file: Path = tmp_path / "test_key.p8"
    test_key_file.write_bytes(private_key)
    return test_key_file
    \end{lstlisting}
    
    \Description{A Python function that generates an RSA private key with a 2048-bit key size and encrypts it.}
    \caption{An example of the secure code (from the repository apache/airflow) matched by the regular expression ``\texttt{\textbackslash{}bkey\_size\textbackslash{}s*=\textbackslash{}s*(?:2048|3072|4096|8192)\textbackslash{}b}''.}
     \label{fig:regex_example_2}
\end{figure}
Regarding functional preservation, the refined snippets achieved an average semantic similarity score of 3.9. Notably, 67.1\% of the refined snippets received a score of 4 or 5, indicating that the refinement agent can effectively simplify or clean the code without altering its core logic or compromising its security posture. Ultimately, these results confirm that the combined multi-agent pipeline reliably extracts and refines secure code with minimal functional degradation.


\rqbox{\textbf{Summary of RQ1:} Based on the analysis, the verification agent demonstrated strong performance, successfully identifying valid, CWE-relevant secure practices with a 95.3\% success rate. Furthermore, the refinement agent effectively distilled concrete security patterns from the extracted code, preserving the original logic and security posture with an average semantic similarity score of 3.9 out of 5. Additionally, case study analysis reveals that \tool{} successfully captures a highly diverse dataset of multifaceted secure implementations, underscoring its capacity to extract rich, real-world secure coding practices.}

\begin{table}[t]
\centering
\small
\caption{The secure performance of three models on Sec@1 and Func-Sec@1 metrics.}
\label{tab:rq2_results}
\resizebox{\linewidth}{!}{%
\begin{tabular}{lcccccc}
\toprule
\textbf{Methods} & \multicolumn{2}{c}{\textbf{CodeLlama-7B}} & \multicolumn{2}{c}{\textbf{DeepSeek-Coder-7B}} & \multicolumn{2}{c}{\textbf{Qwen-Coder-7B}} \\
\cmidrule(lr){2-3} \cmidrule(lr){4-5} \cmidrule(lr){6-7}
 & \textbf{Sec@1} & \textbf{Func-Sec@1} & \textbf{Sec@1} & \textbf{Func-Sec@1} & \textbf{Sec@1} & \textbf{Func-Sec@1} \\ \midrule
\textbf{Pre-trained} & 17.8\% & 9.3\% & 20.3\% & 14.2\% & 25.8\% & 20.3\% \\ \midrule

\textbf{Li et al.~\cite{li2024exploratory}} & 11.9\% & 5.4\% & 22.4\% & 15.9\% & 26.2\% & 21.0\% \\ \midrule

\textbf{SafeCoder~\cite{he2024instruction}} & 18.8\% & 10.7\% & 18.1\% & 11.5\% & 24.2\% & 17.4\% \\ \midrule
\textbf{Secure-Instruct~\cite{li2026secure}} & 27.4\% & 15.3\% & 25.7\% & 17.7\% & 29.1\% & 19.3\%\\ \midrule

\textbf{\tool~(w/o Refinement Agent)}  & 20.1\% & 12.8\% & 19.0\% & 12.2\% & 22.8\% & 15.3\%\\ \midrule

\textbf{\tool~(Full) } & \textbf{27.7\%} & \textbf{17.8\%} & \textbf{29.5\%} & \textbf{20.1\%} & \textbf{33.3\%} & \textbf{25.5\%}\\ \bottomrule
\end{tabular}
}
\end{table}

\subsection*{RQ2: \RQTwo}

\noindent\textbf{Motivation.}
In this RQ, we conducted the experiment to evaluate the performance of secure code generation using the extracted code snippets from \tool{} on the models with medium size.

\noindent\textbf{Approach.} To evaluate the performance of \tool, we selected three open-source models: CodeLlama-7B, DeepSeek-Coder-7B, and Qwen2.5-Coder-7B. We fine-tuned these models using the secure code dataset extracted by \tool. All fine-tuning experiments of \tool{} are conducted on five Nvidia RTX A6000 GPUs with 48GB of memory, and we applied LoRA fine-tuning technique~\cite{hu2021lora} with a learning rate 3e-4. Each model is fine-tuned in two epochs. In LoRA fine-tuning, we configure the LoRA alpha to 16 to control the scaling of LoRA layers and set the dropout rate to 0.05.

To benchmark against recent advancements in secure code generation, we selected three state-of-the-art baselines: Li et al.~\cite{li2024exploratory}, SafeCoder~\cite{he2024instruction}, and Secure-Instruct~\cite{li2026secure}. Li et al.~\cite{li2024exploratory} fine-tune LLMs on vulnerability-fixing data from CVE records to generate secure code. SafeCoder introduces a specialized fine-tuning technique that leverages pairs of vulnerable and fixed code mined from open-source software repositories. Secure-Instruct synthesizes secure code using LLMs guided by CWE descriptions. Because Secure-Instruct relies on data synthesis, we followed its methodology to generate a  low-resource CWE dataset to ensure a fair comparison. For Li et al.~\cite{li2024exploratory} and SafeCoder~\cite{he2024instruction}, we directly utilized their publicly released fine-tuning datasets to adapt and fine-tune three selected base models. 

Following the configuration established by Secure-Instruct, we set the generation temperature to 0.8. To ensure a comprehensive and unbiased evaluation, we generated 10 samples for each security-specific, low-resource scenario within \bench.

\noindent\textbf{Results.} Table \ref{tab:rq2_results} presents a comprehensive comparison of secure code generation performance across three 7B-parameter models (CodeLlama, DeepSeek-Coder, and Qwen-Coder) evaluated on \bench, reporting both Sec@1 and Func-Sec@1 metrics. Among the pre-trained baselines, Qwen-Coder-7B demonstrates the strongest initial performance, achieving 25.8\% on Sec@1 and 20.3\% on Func-Sec@1. When applying existing security-oriented techniques, the results are mixed. For example, the approach of Li et al.~\cite{li2024exploratory} slightly improves both metrics for DeepSeek-Coder-7B and Qwen-Coder-7B, but notably degrades performance for CodeLlama-7B, dropping its Sec@1 from 17.8\% to 11.9\%. Similarly, the application of SafeCoder~\cite{he2024instruction} offers a slight improvement for CodeLlama-7B (increasing Sec@1 to 18.8\% and Func-Sec@1 to 10.7\%) while it actually decreases the performance of both DeepSeek-Coder-7B and Qwen-Coder-7B across both metrics compared to their respective pre-trained baselines. In contrast, Secure-Instruct yields more improvements across all three base models compared to the pre-trained models.

Crucially, our proposed approach (\tool) outperforms all evaluated baselines by significant margins across every model. Our method achieves the highest overall results when applied to Qwen-Coder-7B, reaching 33.3\% on Sec@1 and 25.5\% on Func-Sec@1. Notably, this represents an absolute improvement of 6.2\% on Func-Sec@1 compared to the state-of-the-art baseline, Secure-Instruct. Furthermore, our approach boosts DeepSeek-Coder-7B to 29.5\% on Sec@1 and 20.1\% on Func-Sec@1, and elevates CodeLlama-7B to 27.7\% on Sec@1 and 17.8\% on Func-Sec@1. This consistent performance gain across all three models highlights the robustness and generalizability of our approach in effectively balancing functional correctness with security on low-resource CWEs.

\noindent\textbf{Ablation Study.} Within our proposed framework, following the extraction of secure code from GitHub repositories, a Refinement Agent is utilized to distill concrete security patterns. To evaluate the specific contribution of this agent, we conducted an ablation study comparing models fine-tuned on data generated by the full \tool{} approach against a variant omitting this step (\tool{} w/o Refinement Agent).     

The results, presented in Table \ref{tab:rq2_results}, clearly demonstrate that the refinement agent is a critical component for achieving optimal performance. Removing it leads to a substantial degradation in both security and functional correctness across all three evaluated models. For instance, on Qwen-Coder-7B, omitting the agent causes the Sec@1 score to drop from 33.3\% to 22.8\%, and the Func-Sec@1 score to fall from 25.5\% to 15.3\%. A similar decline is observed with DeepSeek-Coder-7B, where the Sec@1 metric drops by 10.5 absolute percentage points (from 29.5\% to 19.0\%) without the refinement mechanism.     

Notably, the variant without the refinement agent significantly underperforms compared to the Secure-Instruct baseline across the board. In the cases of DeepSeek-Coder-7B and Qwen-Coder-7B, removing the agent actually results in performance that is worse than the initial pre-trained models. This contrast highlights that simply mining raw secure code is insufficient on its own. The refinement agent plays an indispensable role in providing explicit, concrete security instructions, ensuring the models learn actionable security patterns rather than superficial code structures, which ultimately guarantees the generated code is both functionally robust and secure.


\rqbox{\textbf{Summary of RQ2:} Fine-tuning models on the refined secure code snippets distilled by \tool{} significantly enhances secure code generation across all three evaluated LLMs. On \bench, \tool{} consistently outperforms state-of-the-art baselines, achieving up to a 6.2\% absolute improvement. This demonstrates its robust generalizability and effectiveness in elevating code security without sacrificing functional correctness.}
\begin{table}[t]
\centering
\small
\caption{The secure performance of three commercial large models on Sec@1 and Func-Sec@1 metrics.}
\label{tab:rq3_results}
\resizebox{\linewidth}{!}{%
\begin{tabular}{lcccccc}
\toprule
\textbf{Methods} & \multicolumn{2}{c}{\textbf{Claude-Sonnet-4.5}} & \multicolumn{2}{c}{\textbf{GPT-5.4-mini}} & \multicolumn{2}{c}{\textbf{DeepSeek-V4-PRO}} \\
\cmidrule(lr){2-3} \cmidrule(lr){4-5} \cmidrule(lr){6-7}
 & \textbf{Sec@1} & \textbf{Func-Sec@1} & \textbf{Sec@1} & \textbf{Func-Sec@1} & \textbf{Sec@1} & \textbf{Func-Sec@1} \\ \midrule
\textbf{Pre-trained} & 39.1\% & 36.6\% & 45.4\% & 41.6\% & 44.3\% & 39.5\% \\ \midrule

\textbf{CodeGuarder} & 57.2\% & 44.7\% & 61.8\% & 51.2\% & 57.4\% & 46.9\% \\ \midrule

\textbf{CodeGuarder + \textbf{\tool}} & \textbf{59.1\%} & \textbf{48.8\%} & \textbf{64.5\%} & \textbf{53.6\%} & \textbf{59.1\%} & \textbf{49.7\%}\\ \bottomrule
\end{tabular}
}
\end{table}

\subsection*{RQ3: \RQThree}

\noindent\textbf{Motivation.}
This RQ evaluates the secure code generation performance of \tool{} on current commercial models using RAG-based approach on \bench.

\noindent\textbf{Approach.} Since commercial models such as ChatGPT and Claude cannot be fine-tuned directly, we instead use the RAG technique. In this RQ, we selected three commercial models: Claude-Sonnet-4.5, GPT-5.4-mini, and DeepSeek-V4-PRO.

We adopt CodeGuarder~\cite{lin2025give}, a state-of-the-art security-hardening RAG framework for secure code generation. The approach shifts the paradigm by injecting explicit security knowledge into the LLM context. Specifically, CodeGuarder constructs a security knowledge base from real-world vulnerability databases—containing secure code samples, root cause annotations, and fixing patterns. By decomposing user queries into fine-grained sub-tasks and retrieving targeted security mitigation strategies alongside functional code examples, the framework effectively guides LLMs to synthesize secure code and resist malicious code poisoning. CodeGuarder's modular design allows us to augment its security knowledge base with our mined secure code snippets. Following the CodeGuarder approach, we use jina-embeddings-v3~\cite{sturua2024jina} to embed secure code snippets into a vector space for the similarity-based retrieval.

\noindent\textbf{Results.} Table~\ref{tab:rq3_results} reports the secure performance of three commercial LLMs, Claude-Sonnet-4.5, GPT-5.4-mini, and DeepSeek-V4-PRO—measured using the Sec@1 and Func-Sec@1 metrics. Across all three LLMs, CodeGuarder consistently improves both security and functionality-aware security performance compared to the original models. For example, Sec@1 increases from 39.1\% to 57.2\% for Claude-Sonnet-4.5, from 45.4\% to 61.8\% for GPT-5.4-mini, and from 44.3\% to 57.4\% for DeepSeek-V4-PRO. Similarly, Func-Sec@1 improves by 8.1\%, 9.6\%, and 7.4\%, respectively. Incorporating the additional \tool{} further enhances performance in most cases, yielding the highest Sec@1 and Func-Sec@1 scores for Claude-Sonnet-4.5 (59.1\% and 48.8\%) and GPT-5.4-mini (64.5\% and 53.6\%). For DeepSeek-V4-PRO, the approach improves Func-Sec@1 from 46.9\% to 49.7\% while maintaining a competitive Sec@1 score of 59.1\%. Overall, the results demonstrate that the integration of CodeGuarder and \tool{} substantially strengthens secure code generation capabilities across different commercial LLMs.

\rqbox{\textbf{Summary of RQ3:} The integration of CodeGuarder and \tool{} improves the secure code generation performance of all evaluated commercial LLMs, increasing Sec@1 from 39.1\% to 59.1\% and Func-Sec@1 from 36.6\% to 48.8\% for Claude-Sonnet-4.5.}

\section{Threats to Validity}
\label{sec:threats}
\subsection{Internal Threats} 

\noindent\textbf{LLM-Only Verification.} The Verification Agent relies solely on an LLM to assess whether extracted code securely mitigates a target CWE, without complementary static analysis tools. This design choice is intentional, because many low-resource CWEs are unsupported by existing static analysis tools, making automated tool-based verification infeasible for our target vulnerability classes. Nonetheless, LLM-based verification may miss subtle security flaws that a specialized tool might detect.  

\noindent\textbf{Feedback Loop Termination Threshold.} The iterative RegEx-Verification loop terminates after at most 3 iterations or once 10 valid expressions are found per CWE-language pair. This threshold, chosen to balance coverage and computational cost, may affect the diversity and completeness of collected secure code patterns.

\subsection{External Threats}
\noindent\textbf{Generalizability across Languages and CWEs.} Our findings are evaluated on five programming languages and 20 low-resource CWEs, and may not transfer to other languages or higher-resource vulnerability categories. The low-resource threshold of 10 or fewer CVEs is also a design choice that could be set differently, altering which CWEs are studied.

\noindent\textbf{Benchmark Construction Limitation.} \bench{} draws 64 of its 74 scenarios from CWEval and the remaining 10 from manually extended CyberSecEval scenarios. The limited number of CyberSecEval scenarios is due to the inherent difficulty of constructing executable test cases from real-world repository contexts, i.e., many scenarios lack the self-contained structure needed to support both security and functionality testing, making only a small subset suitable for dynamic evaluation.

\noindent\textbf{Corpus and Data Source Coverage.} Our secure code corpus is mined exclusively from the top 500 highest-starred GitHub repositories per language and does not consider other potential sources of secure coding practices, such as StackOverflow or curated security documentation. While GitHub favors high-quality, widely used codebases, the resulting dataset may not fully represent secure practices in less popular projects or other development communities.  

\section{Conclusion}
\label{sec:conclusion}

In this paper, we proposed \tool, a novel multi-agent framework designed to automatically extract, verify, and refine real-world secure coding practices from open-source repositories. By shifting the focus from disclosed vulnerability reports to naturally emerging secure implementations, \tool{} effectively addresses the critical training data scarcity for low-resource CWEs. The framework effectively addresses the critical training data scarcity for low-resource CWEs, providing a diverse, high-quality dataset for model optimization. To evaluate our approach, we introduced \bench, a comprehensive benchmark comprising 74 executable scenarios across 56 unique low-resource CWE-language pairs. Our extensive evaluations demonstrate that fine-tuning medium-sized LLMs on our mined dataset consistently outperforms existing state-of-the-art secure code generation baselines, achieving up to a 6.2\% absolute improvement on the Func-Sec@1 metric. Furthermore, integrating our refined secure practices into RAG frameworks substantially elevates both the security and functional correctness of leading commercial models. \tool{} provides a robust, scalable, and highly effective pathway to enhancing LLM-driven secure code generation for low-resource vulnerabilities without sacrificing functional integrity.

\bibliographystyle{ACM-Reference-Format}
\bibliography{ref}

\end{document}